\documentclass[a4paper,11pt]{article}
\pdfoutput=1
\usepackage{jinstpub}
\usepackage{booktabs,tikz}
\usetikzlibrary{arrows.meta,positioning}
\makeatletter
\renewcommand{\@fpheader}{}
\makeatother
\newcommand{\ps}{\,\mathrm{ps}}
\newcommand{\ns}{\,\mathrm{ns}}
\newcommand{\wrap}{\operatorname{wrap}}

\title{Joint calibration of a dual-chain FPGA TDC for the BESIII fast luminosity monitor}

\author[1]{Sheng Dong\note{Corresponding author.}}
\affiliation{Institute of High Energy Physics, Chinese Academy of Sciences, Beijing, China}
\emailAdd{dongsheng@ihep.ac.cn}
\hypersetup{pdfauthor={Sheng Dong},pdftitle={Joint calibration of a dual-chain FPGA TDC for the BESIII fast luminosity monitor}}
\abstract{The proposed BESIII fast luminosity monitor uses pulse width
to correct for time walk in the readout of LYSO crystals coupled to
silicon photomultipliers. The time-to-digital converter (TDC) in the
back-end FPGA measures each pulse edge with two delay lines. Switching between the lines near a clock-region
boundary can skip a time code even when both lines cover all 128 codes.
We derive a lower bound on the code width for circular midpoint
readout at fixed alignment and jointly calibrate the two lines to
account for midpoint rounding. For uniform input phase and zero
relative delay, the static RMS error reconstructed from code-density
measurements is 11.243 ps with the deployed algorithm. Midpoint
readout gives 8.304 ps with independent calibration and 8.114 ps
with joint calibration. In a double-pulse test, joint calibration
changed only 1.7\% of the timestamps and reduced the standard
deviation of single-edge residuals against a fitted reference by
0.026 ps. A 24.4 ps offset between even and odd coarse counts
accounted for a third of the residual variance. In a separate run,
offline calibration of the raw address sum by coarse-count parity
reduced the residual standard deviation from 24.983 to 21.010 ps
for timestamps stored in 50 ps steps.}
\begin{document}
\maketitle
\flushbottom
\section{Introduction}
\label{sec:intro}
At the Beijing Electron Positron Collider (BEPCII), the fast
luminosity monitor counts forward photons from radiative Bhabha
scattering~\cite{fast,blm}. Beam tuning relies on the relative
luminosity of individual bunch pairs. A timing error can distort
that profile without changing the total photon count.

BESIII is developing a new monitor using lutetium--yttrium
oxyorthosilicate (LYSO) crystals and silicon photomultipliers
(SiPMs) for its zero-degree calorimeter programme~\cite{zdc}.
The 499.8 MHz radio frequency (RF) defines 396 buckets per
turn~\cite{rf}. Filled bunches in the trains studied here are three
buckets apart, but assigning a pulse to one bucket requires timing
on a $2\ns$ scale. Small pulses cross the threshold later and stay
above it for less time. In beam data the narrowest pulses lag the
widest by $1.73\ns$. Correcting this time walk using time over
threshold (ToT) requires resolving both edges even for pulses
occupying a single sample in the original $0.8\ns$ readout.

Tapped delay lines interpolate between clock edges. The delay of a
carry element varies with its position, particularly near a clock-region
boundary. Previous work has addressed these variations through
dual-phase sampling~\cite{won}, placement and encoding~\cite{zhu,morabito},
bin-width calibration~\cite{kim,chen}, averaging parallel
measurements~\cite{shen} and interleaving calibrated bins~\cite{park}.
Jia et al.~\cite{jia} alternate the roles of two lines to maintain
acquisition during calibration. In the back-end field-programmable
gate array (FPGA) of the BESIII monitor, the two lines of a
time-to-digital converter (TDC) measure the same edge. Rounding
their average to seven bits couples the two calibrations. We
optimise this integer midpoint over overlapping raw bins and
test the predicted gain on recorded pulse pairs.

\section{From the SiPM signal to an RF bucket}
\label{sec:system}
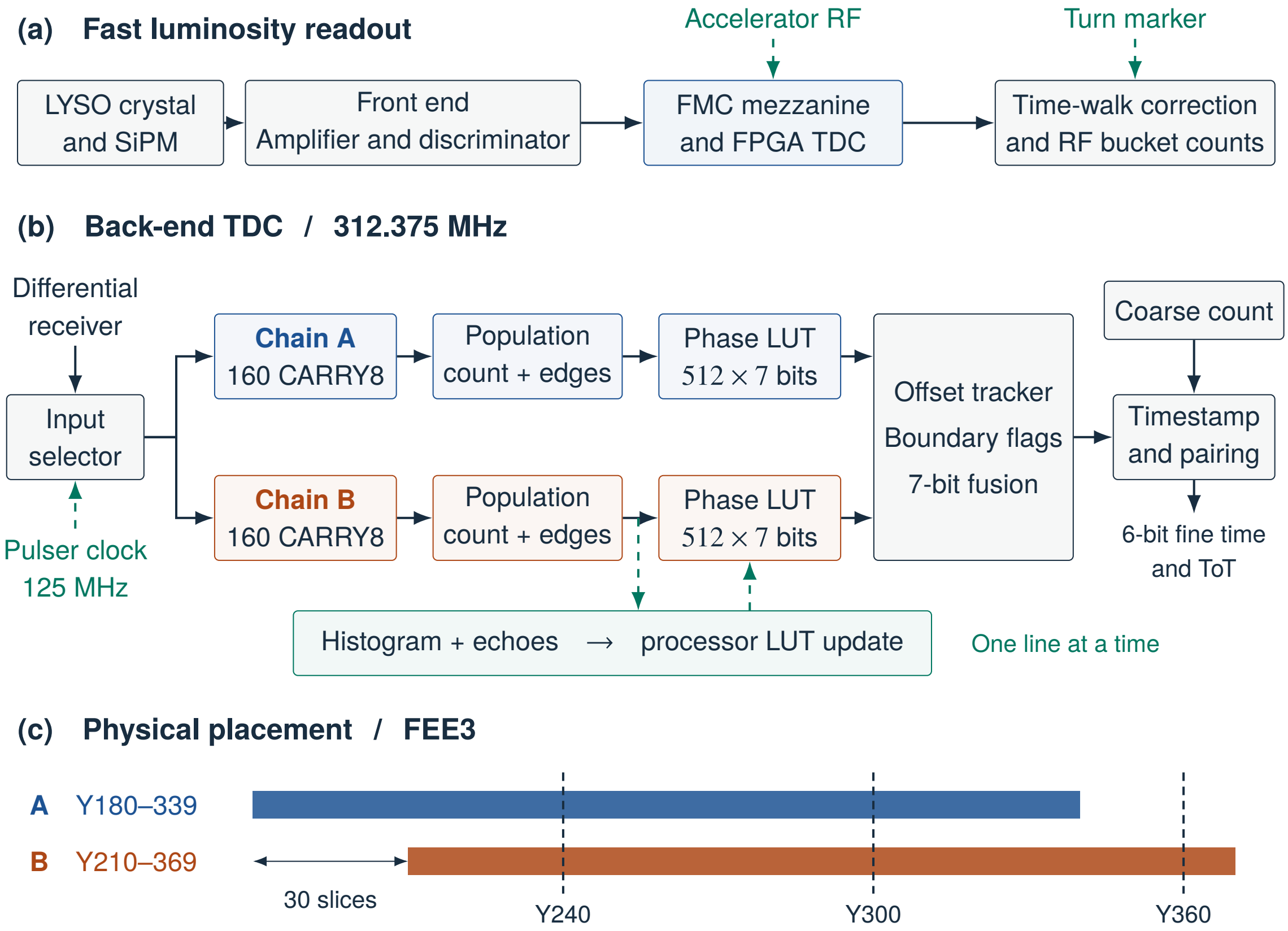
\begin{figure}[tb]
\centering
% Inline vector artwork. Units are centimetres before scaling.
\definecolor{deep}{HTML}{182D40}
\definecolor{aa}{HTML}{1C5293}
\definecolor{bb}{HTML}{AD4716}
\definecolor{cc}{HTML}{007760}
\resizebox{\linewidth}{!}{%
\begin{tikzpicture}[font=\sffamily\small,text=deep,
 box/.style={draw=deep,rounded corners=1.6pt,fill=deep!4,align=center,minimum height=1.05cm,minimum width=2.25cm},
 patha/.style={draw=aa,fill=aa!5},pathb/.style={draw=bb,fill=bb!5},
 conn/.style={-Latex,line width=.8pt,draw=deep},
 ctrl/.style={-Latex,dashed,line width=.8pt,draw=cc}]

\node[anchor=west,font=\sffamily\bfseries] at (-.85,5.02) {(a)\quad Fast luminosity readout};
\node[box,minimum width=2.55cm] (lys) at (.56,3.89) {LYSO crystal\\and SiPM};
\node[box,minimum width=3.44cm] (fee) at (4.18,3.89) {Front end\\Amplifier and discriminator};
\node[box,minimum width=3.20cm,draw=aa,fill=aa!6] (bee) at (8.64,3.89) {FMC mezzanine\\and FPGA TDC};
\node[box,minimum width=3.38cm] (rf) at (13.12,3.89) {Time-walk correction\\and RF bucket counts};
\draw[conn] (lys)--(fee);
\draw[conn] (fee)--(bee);
\draw[conn] (bee)--(rf);
\node[anchor=south,text=cc] (rfclock) at (8.64,4.93) {Accelerator RF};
\node[anchor=south,text=cc] (turn) at (13.12,4.93) {Turn marker};
\draw[ctrl] (rfclock.south)--(bee.north);
\draw[ctrl] (turn.south)--(rf.north);
\node[anchor=west,font=\sffamily\bfseries] at (-.85,2.58) {(b)\quad Back-end TDC \, / \, 312.375 MHz};
\node[box,minimum width=1.7cm] (s) at (0,0) {Input\\selector};
\node[above=6mm of s,align=center] (io) {Differential\\receiver};
\node[below=6mm of s,align=center,text=cc] (cal) {Pulser clock\\125 MHz};
\draw[conn] (io)--(s);
\draw[ctrl] (cal)--(s);
\foreach \y/\m/\sty/\c in {1/A/patha/aa,-1/B/pathb/bb}{
\node[box,\sty] (\m) at (2.85,\y) {\textcolor{\c}{\textbf{Chain \m}}\\160 CARRY8};
\node[box,\sty] (e\m) at (5.6,\y) {Population\\count + edges};
\node[box,\sty] (l\m) at (8.35,\y) {Phase LUT\\$512\times7$ bits};
\draw[conn] (s.east) --(1.25,0)|-(\m);
\draw[conn] (\m)--(e\m);
\draw[conn] (e\m)--(l\m);
}
\node[box,minimum height=3.05cm,minimum width=2.35cm] (mix) at (11.12,0)
{Offset tracker\\[3pt]Boundary flags\\[3pt]7-bit fusion};
\draw[conn] (lA)--(mix.west |- lA);
\draw[conn] (lB)--(mix.west |- lB);
\node[box,minimum width=2cm] (pair) at (13.85,0) {Timestamp\\and pairing};
\node[box,minimum height=.72cm,minimum width=2cm] (coarse) at (13.85,1.57) {Coarse count};
\draw[conn] (coarse.south)--(pair.north);
\node[anchor=north,align=center,font=\sffamily\footnotesize] (outputs) at (13.85,-.95) {6-bit fine time\\and ToT};
\draw[conn] (pair.south)--(outputs.north);
\draw[conn] (mix)--(pair);
\node[box,draw=cc,fill=cc!5,minimum height=.8cm,minimum width=7.9cm] (cpu) at (6.65,-2.55)
{Histogram + echoes\quad $\rightarrow$\quad processor LUT update};
\draw[ctrl] (6.97,-1)--(6.97,-2.15);
\draw[ctrl] (8.35,-2.15)--(lB);
\node[anchor=west,text=cc,font=\sffamily\footnotesize] at (10.96,-2.55) {One line at a time};
\node[anchor=west,font=\sffamily\bfseries] at (-.85,-3.65) {(c)\quad Physical placement \, / \, FEE3};
\foreach \y/\x/\cl/\lab/\lo/\hi in {-4.55/0/aa/A/180/339,-5.25/30/bb/B/210/369}{
\node[anchor=west,text=\cl] at (-.7,\y) {\textbf{\lab}\quad Y\lo--\hi};
\fill[\cl!85] ({2.2+.064*\x},\y-.17) rectangle ({2.2+.064*(\x+160)},\y+.17);
}
\foreach \x/\l in {6.04/240,9.88/300,13.72/360}{
\draw[densely dashed,deep,thick] (\x,-4.15)--(\x,-5.65);
\node[below,font=\sffamily\footnotesize] at (\x,-5.65) {Y\l};
}
\draw[Latex-Latex,deep] (2.2,-5.25)--(4.12,-5.25);
\node[below,font=\sffamily\footnotesize] at (3.16,-5.47) {30 slices};
\end{tikzpicture}}
\caption{Fast luminosity electronics. (a) Detector and readout chain.
(b) One TDC channel. The internal source bypasses the receiver.
(c) Staggered placement of the FEE3 delay lines. Dashed vertical lines
mark clock-region boundaries.}
\label{fig:arch}
\end{figure}

At the east end of BESIII, the 32-channel front end amplifies the
SiPM signals and discriminates them at programmable thresholds.
Differential links carry the pulses to a custom FPGA mezzanine card
(FMC) on a ZCU102 board in the trigger room (figure~\ref{fig:arch}).
The accelerator RF and a turn marker define the bucket number. Two inputs,
labelled FEE2 and FEE3, each feed a dual-chain TDC in the XCZU9EG
FPGA. Its RF-derived sampling clock runs at 312.375 MHz, giving
a period $T=3201.28\ps$ and a fine step $q=T/128=25.01\ps$.

\subsection{Edge encoding and alignment}
Each input drives two lines of 160 CARRY8 primitives. All eight outputs per slice
are sampled and registered again before encoding.
Displacing the launch points by 30 rows places the clock-region
boundaries at different raw positions on the two lines.

Let $p_i$ denote the number of high bits among the eight samples in
slice $i$. The encoder forms $h_i=\mathbf{1}[p_i\geq4]$. A pair
$(h_{i-1},h_i)=(1,0)$ identifies a rising edge because the newer
state is closer to the input. The opposite pattern identifies a falling
edge. The corresponding raw positions are
\begin{align}
 k_{\rm r}&=2(i-1)+\left\lfloor(p_{i-1}+p_i)/4\right\rfloor,\\
 k_{\rm f}&=2(i-1)+\left\lfloor(16-p_{i-1}-p_i)/4\right\rfloor.
 \label{eq:edge}
\end{align}

Two copies of each $512\times7$-bit lookup table (LUT) serve
up to two rising and two falling edges per cycle. The two deployed
channels use 31\,011 FPGA LUTs, 26\,825 flip-flops and ten
18\,kbit RAM blocks.

Let $a$ and $b$ be the calibrated codes. The offset register $o$ puts B
in the coordinate system of A. Define
\begin{equation}
 c=(b+o)\bmod128,\quad d=((c-a+64)\bmod128)-64,\quad
 m=(a+\lfloor d/2\rfloor)\bmod128 .
 \label{eq:mid}
\end{equation}
The signed difference follows the shorter arc. For $a=127$ and
$c=1$, the midpoint is 0. The floor matches an arithmetic right
shift even for negative odd differences.

The tracker updates $o$ in blocks of 32 valid rising-edge pairs
with raw address $30\le k_A\le195$ and neither $k_A$ nor $k_B$
in a boundary window. The fused output $F$ defaults
to $a$ for a valid A edge if the tracker is unlocked, B is absent or $|d|\geq16$.
For an eligible pair the deployed logic selects the other line if
exactly one raw address falls in a boundary window
($k_A=112$--130 or $k_B=52$--70 or 172--190).
Otherwise it uses $m$.

\subsection{Pulse width and time walk}
The fused code $F$ increases with propagation time, so the arrival
phase is $127-F$. The FPGA uses seven fine bits per edge for ToT
and stores six for the leading edge. One RF bucket spans exactly
40 stored steps of $2q=50.02\ps$. The ToT correction precedes
bucket assignment.

\begin{figure}[tb]
\centering
\includegraphics[width=\linewidth]{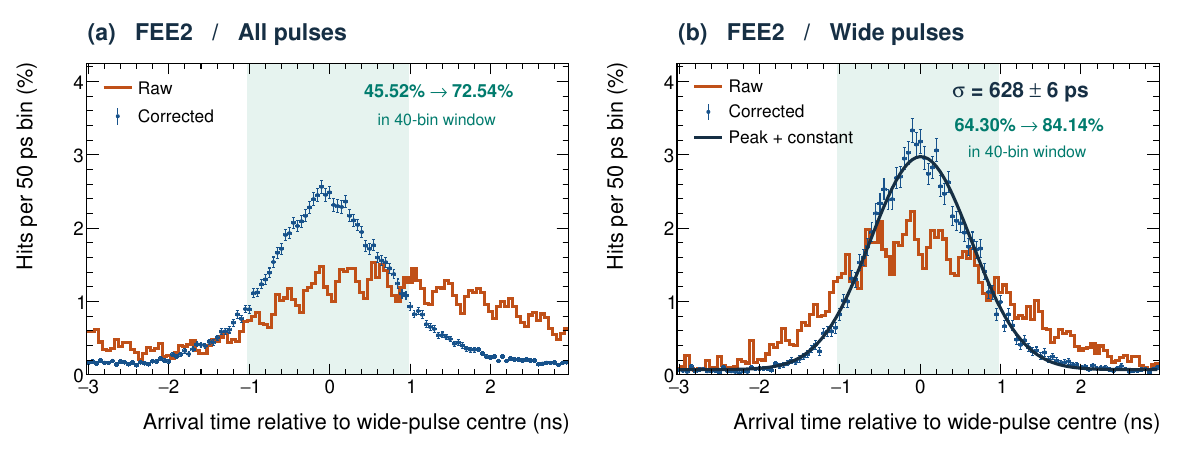}
\caption{Pulse arrival times on FEE2 channel 24 with and without
the ToT correction. Each acquisition is centred on its
wide-pulse circular mean rounded to the nearest stored code.
The shaded window spans 40 codes. (a) All pulses. (b) Wide pulses
only. Each spectrum is normalised to its own total. Error bars
on the corrected spectra show scaled $\sqrt{n}$ counting errors.
The line is a Gaussian plus a constant fitted to the corrected
wide-pulse counts.}
\label{fig:beam}
\end{figure}

Figure~\ref{fig:beam} compares separate acquisitions at 0.455 V
with earlier dual-line firmware. Times are folded modulo the bunch
spacing (120 stored steps). For the three width groups the median
ToT codes were 22, 68 and 112. The difference in circular mean time
between the narrowest and widest groups was $1.726\ns$ before
correction (65\,536 pulses) and $-0.016\ns$ after correction
(32\,768 pulses). The fraction within one bucket rose from 45.52\%
to 72.54\% overall and from 64.30\% to 84.14\% for wide pulses.
The spectra quantify the concentration in time. Measuring assignment
efficiency would require independent bunch labels.

A Poisson fit to the 12\,484 corrected wide pulses gives a Gaussian
width of $628\pm6\ps$ (statistical). The deviance is 148.7 for
116 degrees of freedom, exceeded in 269 of 10\,000 simulated refits.
The Gaussian width approximates the combined spread from the beam,
detector and electronics.

\section{Joint calibration of the delay lines}
\label{sec:joint}
\subsection{Code-density measurements}
Two measurements on the same FEE3 channel (D1 and D2) each yielded
four rising-edge histograms per line, integrated for $0.35$~s each.
In D1 all four A acquisitions preceded B. D2 alternated A and B.
The pulser used a separate 125 MHz clock with 127--142 cycles
between pulses. Each histogram records only one line.

Repeated observations of an edge on successive sampling
ticks give its mean displacement $N_{\rm echo}$ in raw addresses.
The training runs defined a span of $1+\lceil N_{\rm echo}\rceil$
addresses starting at 5. In D1 the active ranges were 5--222 on A and 5--224 on B, containing 1\,314\,751
and 1\,301\,702 entries across all four runs. The widest bins measured 39.02 and
$33.92\ps$, respectively, both wider than one output step.

For the reference comparison (D1, split 1), we calibrated each line
on its first histogram and pooled the remaining three for evaluation. Under uniform illumination,
bin occupancy is proportional to bin width~\cite{calibration}.
With a pseudocount of 0.05, the width and fractional centre of
a bin containing $H_k$ counts are
\begin{equation}
 w_k=T\,\frac{H_k+0.05}{\sum_j(H_j+0.05)},\qquad
 u_k=T^{-1}\left(\sum_{j<k}w_j+\tfrac12 w_k\right).
 \label{eq:width}
\end{equation}

\begin{figure}[tb]
\centering
\includegraphics[width=.97\linewidth]{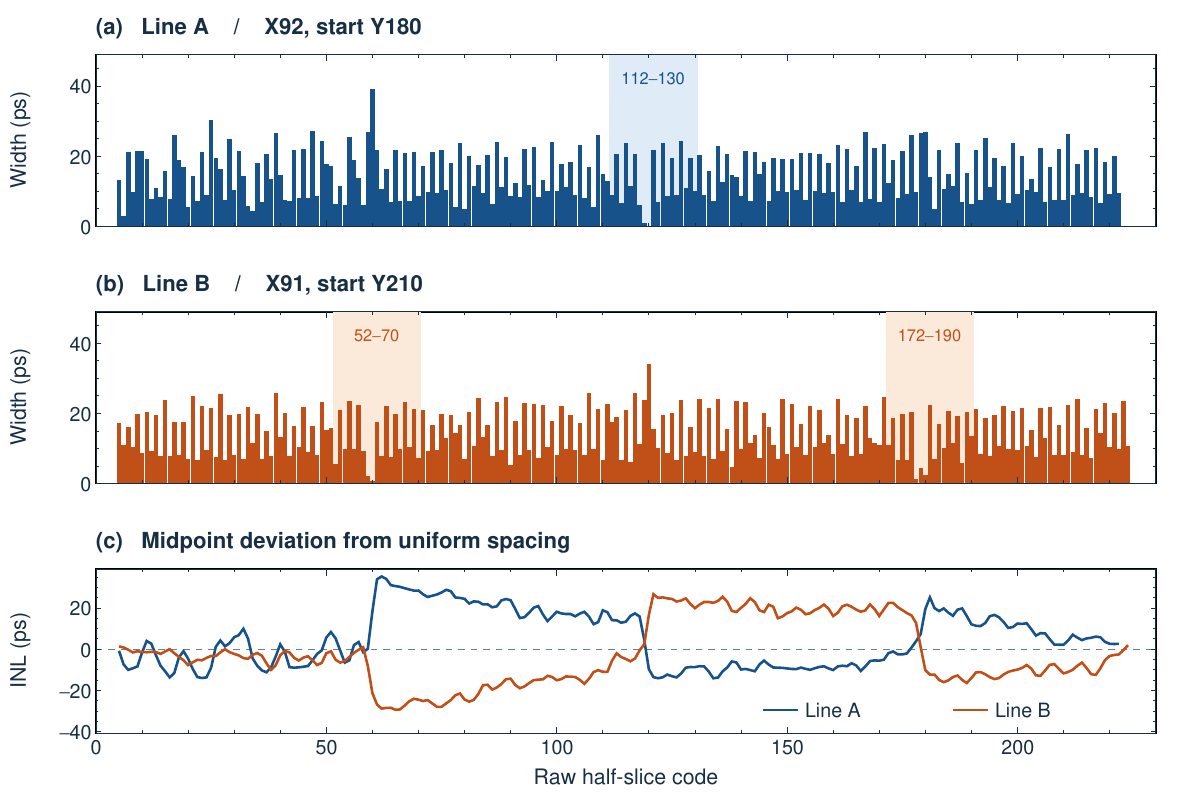}
\caption{Effective widths estimated from the pooled FEE3 data for
(a) line A and (b) line B. Shading indicates the raw-code windows
of the boundary selector. (c) Raw bin centres relative to a uniform
grid of the same length on each line, before the table
correction. The horizontal axis indexes local codes on each line.}
\label{fig:transfer}
\end{figure}

Figure~\ref{fig:transfer} shows alternating wide and narrow bins
even outside the windows used by the boundary selector.

The deployed LUT rounds $127u_k$ to the nearest integer. The nearest
output cell centre gives a different rule, $\lfloor128u_k\rfloor$,
which minimises the squared error for each raw bin but can skip codes
at wide bins. For the independent calibration (I), we minimise the
sum of the width-weighted squared deviations of the raw bin centres
from the output cell centres on each line. The first and last entries
are fixed at 0 and 127, and adjacent entries can differ only by 0 or
$+1$. These constraints guarantee coverage on each line separately.

\subsection{Code coverage under boundary selection and midpoint fusion}
Even with these constraints, selecting one line at a boundary
can lose a code. At a relative delay of $984.769\ps$ the training
offset is 89. A stays at raw address 121 while B moves from 190
to 191. The aligned codes change from $(67,68)$ to $(67,69)$.
Initially both lines are flagged and the output is 67. When B
leaves its window the selector takes B alone and returns 69.
The circular midpoint assigns $7.725\ps$ of phase to the missing
code 68 (figure~\ref{fig:joint}a).

For midpoint readout we retain the tracker masks but use $m$ for
every eligible pair. Fix the delay and offset and assume both
lines remain valid and locked with $|d|<16$ over a full period.
Let $w_*$ be the smallest of the 256 code widths of the two
monotone, fully populated lines.

Unwrap the two staircases as $U$ and $V$ with $V-U=d$ initially.
Each transition advances one or both by one. The bound on $d$
precludes a change of branch, so the unwrapped midpoint is
$M=\lfloor(U+V)/2\rfloor$. It advances by at most one per transition
and by exactly 128 per period.

To bound the width, order all unit advances by phase, listing both
advances at a coincidence. Write their phases as $\tau_i$, extending
the list periodically. The midpoint changes on every second advance.
Each output width therefore equals $\tau_{i+2}-\tau_i$ for some $i$.
Of these three advances at least two belong to the same line, so
$\tau_{i+2}-\tau_i\ge w_*>0$. This includes the wrap and establishes
coverage in phase, irrespective of finite sample occupancy.

\subsection{Optimising the rounded midpoint}
The same code pair illustrates the effect of rounding. Raising A
from 67 to 68 moves the midpoint from 67 to 68 when B is 68. When
B is 69, both choices for A give 68. The best entry for A thus
depends on which bins of B overlap it. The joint calibration (J)
scores both entries on each overlap.

The training edges are merged at zero delay and zero offset.
Let $x_j$ and $p_j$ be the centre and length of overlap $j$ in
units of $q$. A state $(u,v)$ assigns seven-bit codes to the two
raw bins covering that overlap. Define $m_{uv}=\lfloor(u+v)/2\rfloor$
and $e_j(z)=z+1/2-x_j$. The cost of this state is
\begin{equation}
 C_j(u,v)=p_j\left\{[e_j(m_{uv})+\beta]^2+
 \lambda\,[e_j(u)^2+e_j(v)^2]\right\}.
 \label{eq:jointcost}
\end{equation}
The first term penalises error at the fused output. The other two
limit the distortion of each line, including A when it must serve
alone. Integrating squared error over the overlap adds
$(1+2\lambda)p_j^3/12$ to every state, leaving the minimiser unchanged.

With I, the sum $u+v$ is odd over 28\% of the first training
period. The floor then lowers the midpoint by half a code, or
0.14 code on average. We set $\beta=1/8$ to centre the cost near
this mean shift and $\lambda=1$ to weight both lines equally with
the midpoint.

A line may advance by one only when its raw address changes.
Let $D^A_j$ be $\{0,1\}$ at an A edge and $\{0\}$ otherwise, with
$D^B_j$ defined analogously. The dynamic programme is
\begin{equation}
 J_j(u,v)=C_j(u,v)+
 \min_{\delta_A\in D^A_j,\ \delta_B\in D^B_j}
 J_{j-1}(u-\delta_A,v-\delta_B).
 \label{eq:jointdp}
\end{equation}
The first state is $(0,0)$ and the last is $(127,127)$.
At a coincident edge both codes may advance. We restrict the
search to $|e_j(u)|,|e_j(v)|\le2$. Of the $128^2$ states, at most 25 remain
per overlap. An unrestricted search over the 437 overlaps in
the first training set gave the same minimum. Backtracking yields two one-dimensional LUTs.
At run time the two LUTs feed the existing midpoint logic with
the boundary selector bypassed.

\section{Static timing performance}
\label{sec:timing}
\subsection{Reconstructing the transfer function}
Sequential histograms give the two marginal transfer functions.
To combine them we sample A at phase $t$ and B at $(t+s)\bmod T$.
For each assumed delay $s$ we integrate $\exp[2\pi\mathrm{i}(a-b)/128]$
over the training phases accepted by the tracker. Rounding the
argument in code units to the nearest integer (ties to even) gives
$o_s$. We hold this alignment fixed during evaluation. This calculation
models a locked offset and omits the 32-pair tracker updates.

For uniform phase, the centred root-mean-square (RMS) error $R$
of the reconstructed time is
\begin{equation}
 r(t)=\wrap_T[(F(t)+1/2)q-t],\qquad
 R^2=\sum_j\frac{h_j}{T}
 \left[(r(t_j)-\bar r)^2+\frac{h_j^2}{12}\right].
 \label{eq:rms}
\end{equation}
Here $\wrap_T$ maps to $[-T/2,T/2)$ and $\bar r$ is the phase
mean. Consecutive edges of the merged evaluation curves delimit
intervals of length $h_j$ centred at $t_j$. Within each interval
$F$ is constant and $r$ has slope $-1$ on a single wrap branch,
giving the term $h_j^2/12$.

For a monotone staircase, let $b_k$ be the unwrapped edge of code
$k$ and $I_k=b_k-b_0-kq$ its integral nonlinearity (INL) in time
units. In bin $k$ the residual falls linearly from
$q/2-b_0-I_k$ to $-q/2-b_0-I_{k+1}$ on a common branch.
Summing the integrated moments over bins cancels the endpoint
terms since $I_{128}=I_0$. In particular,
$\langle r^2\rangle_t=q^2/12+\langle(b_0+I_k)^2\rangle_k$.
Subtracting the squared mean gives
\begin{equation}
 \bar r=-b_0-\langle I\rangle_k,\qquad
 R^2=q^2/12+\operatorname{Var}_k(I_k).
 \label{eq:inlr}
\end{equation}
Each of the 128 edges has equal weight. The ideal quantisation
term gives $7.22\ps$ RMS. Calibration reduces the spread in the
edge positions about the ideal grid.

\subsection{Contributions from calibration and fusion}
\begin{table}[tb]
\centering
\caption{D1, split 1. Zero-delay RMS errors in ps at the fine and
stored steps. The last column counts delays with missing fine codes
on a 4096-point grid. I, J and S denote independent, midpoint-trained
and selector-trained LUTs.}
\label{tab:main}
\begin{tabular}{@{}llrrr@{}}
\toprule
Calibration & Combination & $R_0(q)$ & $R_0(2q)$ & Delays with gaps\\
\midrule
Endpoint (deployed) & Boundary selection & 11.243 & 16.687 & 0\\
Nearest centre & Boundary selection & 8.635 & 15.221 & 617\\
Independent (I) & Boundary selection & 8.702 & 15.311 & 4\\
Joint (J) & Boundary selection & 8.559 & 15.238 & 4\\
Joint (S) & Boundary selection & 8.512 & 15.172 & 4\\
Independent (I) & Midpoint & 8.304 & 15.046 & 0\\
Joint (J) & Midpoint & 8.114 & 14.907 & 0\\
\bottomrule
\end{tabular}
\end{table}

With boundary selection, replacing I by J reduces the fine-time RMS $R_0$ from
8.702 to $8.559\ps$ (table~\ref{tab:main}). Optimising the selected
code in place of $m_{uv}$ in eq.~\eqref{eq:jointcost} gives
$8.512\ps$ (S). All three skip code 68 at the same four sampled delays.

\begin{figure}[tb]
\centering
\includegraphics[width=\linewidth]{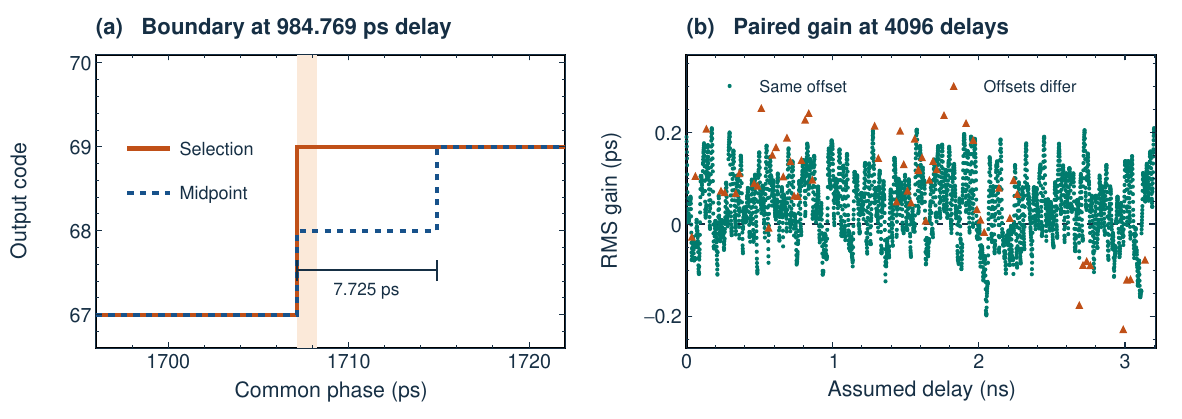}
\caption{Selection and midpoint fusion on the first data split.
(a) With independent tables, B leaves its boundary window
$1.053\ps$ before A enters raw position 122 (shading). The bracket
shows the width of midpoint code 68. (b) Independent minus joint
midpoint RMS at matched relative delays. Triangles mark the 55
delays where the trained offsets differ.}
\label{fig:joint}
\end{figure}

\begin{figure}[tb]
\centering
\includegraphics[width=\linewidth]{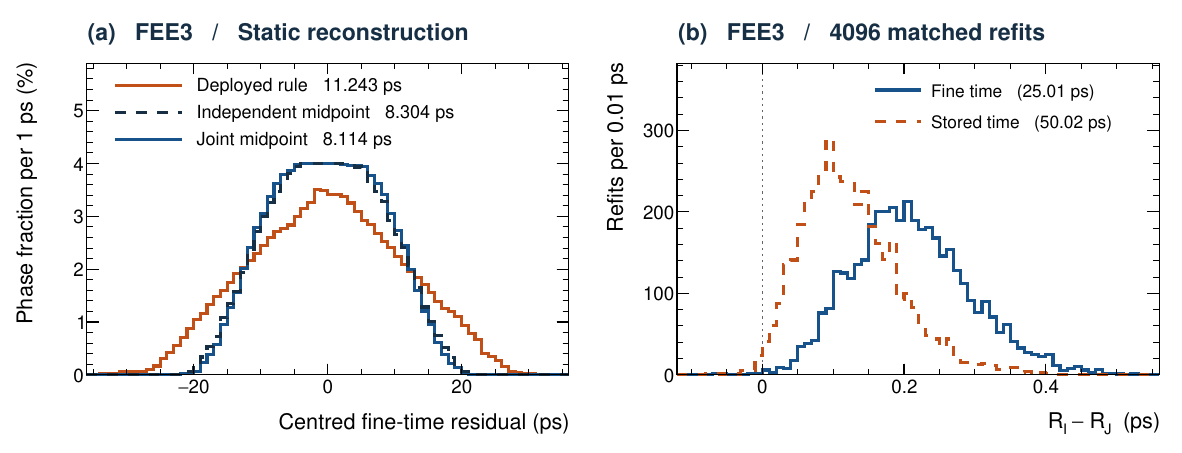}
\caption{FEE3 at zero relative delay. (a) Signed residuals for
the first split. Each bin gives the fraction of a uniform phase
period in a $1\ps$ interval. The legend gives the centred RMS
before binning. (b) Gain from joint training with midpoint fusion,
evaluated at two encoding steps on the same 4096 resampled
training and evaluation sets. Negative values favour the
independent tables.}
\label{fig:tdc}
\end{figure}

Replacing the selector by the midpoint reduces $R_0$ by $0.398\ps$
with I. Joint training changes seven entries on A and six on B,
lowering $R_0$ by a further $0.190\ps$ to $8.114\ps$. The peak INL
remains $13.335\ps$, but its standard deviation (SD) falls from 4.102 to $3.702\ps$
(eq.~\eqref{eq:inlr}). The absolute centred error exceeds $20\ps$
over 7.20\% of the period with the deployed rule and 0.10\% with
the jointly calibrated midpoint (figure~\ref{fig:tdc}a).

Training on one run and evaluating on the other three, then
reversing the roles, gave eight overlapping D1 splits. J reduced
$R_0$ by 0.066--$0.201\ps$ relative to I. In split 1, $\beta=0$,
$1/8$ and $1/4$ gave 8.218, 8.114 and $8.119\ps$ at $q$ and
15.018, 14.907 and $14.863\ps$ at $2q$. At $q$, $1/4$ gave a
lower error than $1/8$ in six splits. On pooled D2 data the same
three split-1 fits gave 8.265, 8.164 and $8.207\ps$ at $q$. We use
$1/8$ throughout unless stated otherwise.

For split 1, we resampled each histogram at fixed total from its
empirical multinomial distribution, using the same 4096 draws for
I and J (table~\ref{tab:resample}). Resampling training counts
entails refitting the tables. The SD of $R_{\rm J}$ was $0.105\ps$
for training fluctuations alone and $0.048\ps$ for evaluation alone.

\begin{table}[tb]
\centering
\caption{Zero-delay RMS and paired gain in ps, split 1. The three
resampling columns give mean $\pm$ sample SD. The median and
central 95\% refer to varying both sets.}
\label{tab:resample}
\small
\setlength{\tabcolsep}{3.4pt}
\begin{tabular}{@{}llrrrrrr@{}}
\toprule
Step & Map & Nominal & Training only & Evaluation only & Both & Median & Central 95\%\\
\midrule
$q$ & I & 8.304 & $8.519\pm0.117$ & $8.364\pm0.047$ & $8.572\pm0.130$ & 8.557 & 8.358--8.878\\
 & J & 8.114 & $8.304\pm0.105$ & $8.179\pm0.048$ & $8.362\pm0.125$ & 8.342 & 8.171--8.665\\
 & I $-$ J & 0.190 & $0.215\pm0.080$ & $0.184\pm0.031$ & $0.210\pm0.083$ & 0.205 & 0.065--0.390\\
\midrule
$2q$ & I & 15.046 & $15.122\pm0.092$ & $15.075\pm0.027$ & $15.151\pm0.098$ & 15.140 & 14.986--15.379\\
 & J & 14.907 & $14.996\pm0.070$ & $14.940\pm0.030$ & $15.027\pm0.081$ & 15.017 & 14.895--15.216\\
 & I $-$ J & 0.139 & $0.126\pm0.067$ & $0.135\pm0.016$ & $0.124\pm0.068$ & 0.116 & 0.013--0.279\\
\bottomrule
\end{tabular}
\end{table}

When both sets varied, the median $R_{\rm J}$ was $8.342\ps$,
above the nominal $8.114\ps$. The two estimates were correlated
($r=0.79$), with a median paired gain of $0.205\ps$. J gave a
larger error in seven draws (figure~\ref{fig:tdc}b). All seven
retained full coverage and three still favoured I on the original
evaluation data. The percentiles describe the effect of adding
counting fluctuations to the observed histograms.

\subsection{Delay dependence and repeatability}
Between successive differences of training edge times, the
complex integral defining $o_s$ varies linearly with $s$. Its
intersections with rays at half-integer code angles give the
offset changes. For maximum absolute single-line errors $E_A,E_B$
over the local bins, the circular triangle inequality gives
$q|d|\le E_A+E_B+\sup_s|\wrap_T(s+qo_s)|<2.698q$ for both
midpoint methods in all eight splits. Thus $|d|\le2$ throughout.

Crossings of A and shifted B edges subdivide each interval of
constant offset. Midpoint boundaries then have slope 0 or $-1$, so widths
are affine and $R^2$ is convex by eq.~\eqref{eq:inlr}. Endpoints
and one-sided limits suffice for minimum width and maximum RMS.
For I with boundary selection, code 68 vanished over a delay
interval of width $3.252\ps$ in split 1. Ten further isolated
delays with missing codes lay between grid points.

In split 1, $R_{\rm I}-R_{\rm J}$ averaged $0.042\ps$ over
$s=jT/4096$, $0\le j<4096$. J increased the error at 1205 delays
(figure~\ref{fig:joint}b). Over continuous
delay, the largest RMS error rose from 9.126 to $9.166\ps$, while
the minimum code width stayed at $6.006\ps$. At zero delay the minimum width
increased from 9.165 to $11.413\ps$. Reducing $\lambda$
to 0.1 improved $R_0$ to $7.951\ps$ but raised the worst RMS error
to $9.425\ps$ and narrowed the minimum width to $4.738\ps$.
Even with $\lambda=1$, the minimum J width fell below $5\ps$
in four of the eight splits, reaching $4.574\ps$ in split 5.

At $\lambda=1$ the two RMS maxima differ by $0.040\ps$ and
occur at different delays. For the paired loss
$L_{\max}=\sup_s(R_{\rm J}-R_{\rm I})$, interior extrema matter.
On each common segment, $RR''=\operatorname{Var}_k(b'_k)-(R')^2$
by eq.~\eqref{eq:inlr}. The edge slopes are 0 or $-1$, so
$0\le R''\le1/(4R)$. Adaptive subdivision of these segments gave
$L_{\max}=0.313\ps$ in split 1.

The D1 tables gave $8.164\ps$ on all four D2 runs
(table~\ref{tab:days}). On D2 runs 2--4, refitting with D2 run 1
reduced $R_{\rm J}$ from 8.156 to $8.149\ps$ but raised $L_{\max}$
from 0.366 to $0.406\ps$. The refit gave a larger $R_{\rm J}$ in
4396 of 10\,000 paired resamples of the evaluation data.

\begin{table}[htbp]
\centering
\caption{Transfer of the FEE3 calibration between data sets D1 and D2.
Values are in ps. Each fit uses run 1 of the indicated data set.
All quantities except the maximum paired loss use zero delay.
$\Delta R=R_{\rm I}-R_{\rm J}$.}
\label{tab:days}
\small
\setlength{\tabcolsep}{5pt}
\begin{tabular}{@{}llrrrrrr@{}}
\toprule
Fit & Evaluation & $R_{\rm I}$ & $R_{\rm J}$ & $\Delta R$ &
$\sigma_{\rm INL,J}$ & $\min W_{\rm J}$ & $L_{\max}$\\
\midrule
D1 & D1, 2--4 & 8.304 & 8.114 & 0.190 & 3.702 & 11.413 & 0.313\\
D1 & D2, 1--4 & 8.366 & 8.164 & 0.202 & 3.811 &  9.198 & 0.330\\
D1 & D2, 2--4 & 8.339 & 8.156 & 0.183 & 3.793 & 10.263 & 0.366\\
D2 & D2, 2--4 & 8.348 & 8.149 & 0.199 & 3.780 &  9.268 & 0.406\\
\bottomrule
\end{tabular}
\end{table}

With D1 tables on all D2 runs, J increased $R$ at 1253 of 4096
delays, including 1236 with equal offsets. For $\delta=I_{\rm J}-I_{\rm I}$,
eq.~\eqref{eq:inlr} gives $R_{\rm J}^2-R_{\rm I}^2=
\operatorname{Var}(\delta)+2\operatorname{Cov}(I_{\rm I},\delta)$.
At zero delay, cancellation of the original INL outweighed the
added variance ($(8.40-11.73)\ps^2$). At $2050.82\ps$ the sign
reversed ($(17.94-14.63)\ps^2$).

\subsection{Stored arrival times and phase sampling}
For an isolated, correctly paired leading edge, the stored fine
time is $z=\lfloor(127-F)/2\rfloor=63-\lfloor F/2\rfloor$.
In propagation order, codes $2j$ and $2j+1$ merge into
$[b_{2j},b_{2j+2})$ with centre estimate $(2j+1)q$. The merged
edge displacement is $b_{2j}-b_0-2jq=I_{2j}$. Reversing the
coordinate leaves the variance unchanged, so for a monotone
midpoint output eq.~\eqref{eq:inlr} gives
\begin{equation}
 R_{2q}^2=\frac{(2q)^2}{12}+\operatorname{Var}_{j=0,\ldots,63}(I_{2j}) .
 \label{eq:stored}
\end{equation}
Direct integration confirmed eq.~\eqref{eq:stored} in all
4096 draws. At zero delay on D1, the stored I and J codes differ over 1.85\%
of the period. The even-edge INL standard deviation falls from
4.228 to $3.703\ps$ and the stored RMS from 15.046 to $14.907\ps$.
Every method in table~\ref{tab:main} retained all 64 stored codes
on the D1 grid, even when fine code 68 was absent.

At $2q$, J gave a larger RMS in 39 of 4096 refits and tied in two
(figure~\ref{fig:tdc}b). Across the 4096 delays with D1 tables,
the mean gain was $0.020\ps$ on D1 and $0.009\ps$ on D2, with
larger errors for J at 1506 and 1781 delays, respectively.
These averages give each delay equal weight. The distribution
in operation is unknown.

At the nominal clock ratio of $2499/1000$ the pulser visits
at most 1000 phases. The sensitivity analysis mapped the observed
cumulative fractions to quantiles of $[1+0.02\cos(2\pi t/T+\phi)]/T$.
For uniform test phases, $R_{\rm J}>R_{\rm I}$ at zero delay for 21 of
64 equally spaced $\phi$ values. Even with uniform illumination, shifting B at random by
$+25$ or $-25\ps$ with equal probability leaves both marginal
distributions unchanged and reverses the ranking at $o=0$.
Resolving this ambiguity requires the two raw addresses from
the same pulse.

\section{Event-by-event double-pulse test}
\label{sec:events}
\subsection{Measurement and event selection}
A dedicated FEE3 configuration recorded the coarse count and both
raw addresses per rising edge. The 125 MHz source bypassed the
front end and receiver and generated a pair every 257 cycles. Each
of 512 rounds comprised nine batches of 255 pairs in random order,
one per separation (32, 40, 64, 128, 392, 792, 1032, 1592 and
$1800\ns$). Recalibration on 360 separate batches with the original
weights gave spans of 215 and 219 addresses and a circular mean
offset of $-7$ codes for both I and J.

Each pulse had to yield one candidate cycle 5--9 ticks after launch,
with both lines valid and no second edge. Of 1\,175\,040 pairs,
914\,417 passed. Restricting the addresses to the range common to
both calibrations left 914\,012 (77.79\%) without a residual cut.
Acceptance ranged from 73.7\% to 86.0\% across separations.
Both recalibrated mappings populated fine codes 8--121.

For each mapping we fitted $t=a_0+a_1k$ on one random group
of pairs per batch to predict the other group, then exchanged
groups. Pair $i$ has launch indices $k=257i$ and $257i+G$ for
spacing $G$ in pulser cycles. The SD $\sigma$ of the 1\,828\,024
residuals includes prediction error from this internal reference.
Intervals use the two timestamps directly.

\begin{figure}[tb]
\centering
\includegraphics[width=\linewidth]{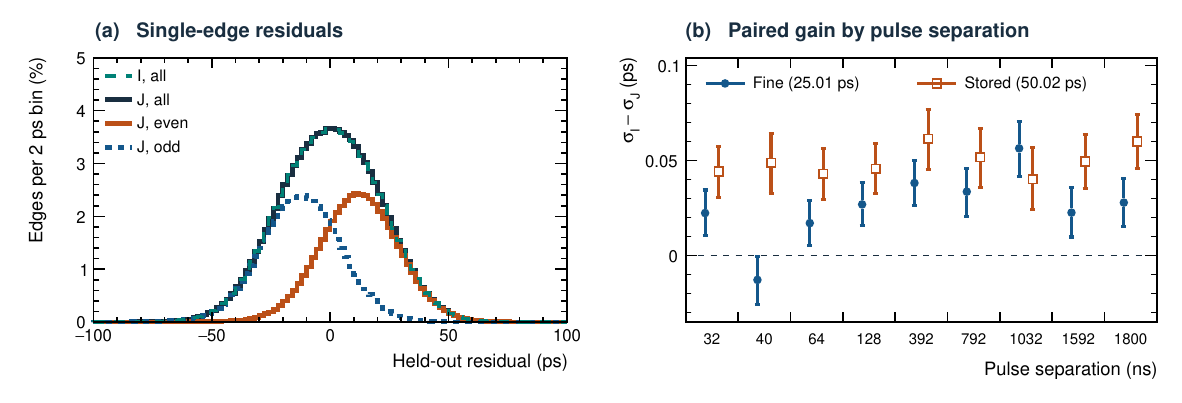}
\caption{FEE3 double-pulse replay. (a) Fine-time residuals with
the recalibrated tables. The J components by coarse-count parity share
the all-edge normalisation. (b) Paired gain at each separation.
Bars are pointwise 95\% percentile intervals from 4096 paired
resamples of whole rounds.}
\label{fig:pair}
\end{figure}

Recalibration for this configuration had a larger effect than
joint training. At $q$, $\sigma_{\rm J}$ fell from 27.124 to $20.935\ps$ and
$\sigma_{\rm I}$ from 27.289 to $20.961\ps$ on the same edges and
groups (figure~\ref{fig:pair}).

\subsection{Coarse-clock parity and the reference}
Splitting the J residuals by coarse-count parity reveals an offset
of $24.4\ps$ (figure~\ref{fig:pair}a). The mean was $+12.170\ps$ for
916\,108 edges on even counts and $-12.223\ps$ for the rest.
For group sizes $n_p$,
means $\mu_p$ and sample variances $s_p^2$ with $N=n_e+n_o$,
\[
 \sigma_{\rm J}^2=
 \frac{\sum_{p=e,o}(n_p-1)s_p^2}{N-1}
 +\frac{n_e n_o}{N(N-1)}(\mu_e-\mu_o)^2
 =(289.52+148.75)\,\mathrm{ps}^2 .
\]
The between-group term accounts for 33.9\% of the variance.
At $40\ns$, direct interval errors averaged $-25.26\ps$ for
even-to-odd pairs and $+22.42\ps$ for odd-to-even pairs.
At $32\ns$ both pulses always shared parity. Their residual
correlation of 0.71 precludes inferring a single-edge SD by
dividing the interval SD by $\sqrt{2}$. Neither observable
separates clock fluctuations from intrinsic TDC noise.

\subsection{Calibration gain before and after storage}
I and J differed in seven of 434 entries. Of 53\,729 edges using
these entries, 30\,618 changed timestamp after midpoint rounding
(table~\ref{tab:events}). With the I prediction fixed, 16\,195
absolute residuals decreased and 14\,423 increased. Address 185 on
A alone reduced the mean squared error by $1.299\ps^2$. The three
changes on B increased it by $0.473\ps^2$. The net reduction over
all seven entries was $1.059\ps^2$.

\begin{table}[tb]
\centering
\caption{Offline double-pulse replay on the same accepted edges.
Gain is $\sigma_{\rm I}-\sigma_{\rm J}$, in ps. The 95\% interval
uses 4096 paired resamples of the 512 rounds with fixed tables,
cuts and prediction groups.}
\label{tab:events}
\begin{tabular}{@{}lrrrrr@{}}
\toprule
Step (ps) & Changed edges & $\sigma_{\rm I}$ (ps) & $\sigma_{\rm J}$ (ps) & Gain & 95\% interval\\
\midrule
25.01 & 30\,618 (1.675\%) & 20.961 & 20.935 & 0.0256 & 0.0214--0.0296\\
50.02 & 13\,551 (0.741\%) & 24.452 & 24.403 & 0.0491 & 0.0443--0.0537\\
\bottomrule
\end{tabular}
\end{table}

With separate reference fits, the variance fell by $1.0724\ps^2$.
Dividing by $\sigma_{\rm I}+\sigma_{\rm J}=41.8954\ps$ gives
$0.0256\ps$. Even the static D1 variance reduction ($3.124\ps^2$)
would yield only $0.075\ps$ at this spread. At $2q$, fewer edges
crossed a retained boundary but each change was twice as large.
The variance fell by $2.398\ps^2$ on the same pairs before ToT
correction.

For these recalibrated tables the predicted fine-time gain is
$0.097\ps$ at zero delay. At the delay estimated from the circular
mean of the B minus A bin centres ($166.3\ps$, $o=-7$) it falls
to $0.005\ps$. Reducing that delay by $5\ps$ gives $-0.008\ps$.

The measured gain was $0.0252\ps$ for alternating pair assignments
and $0.0210\ps$ with echoes allowed (1\,066\,788 pairs).
At $40\ns$, the pointwise interval for the $-0.0128\ps$ gain
excluded zero. The Bonferroni interval for nine separations
extended from $-0.0316$ to $+0.0045\ps$.

\section{Calibration by coarse-clock parity}
\label{sec:parity}

\subsection{Preserving the fine codes}
Subtracting one fine count on even cycles nearly compensates the
$24.4\ps$ offset. Clipping at zero merges positions 0 and 1 and
leaves 127 unused. The only non-decreasing map of 128 positions
onto all 128 is the identity, so we correct the raw address sum
$S=k_A+k_B$ before quantisation.

In the revised FEE3 configuration, the parity of the coarse count
$C$ had a fixed relation to the clock divider. The FPGA returned
the recalibrated midpoint ($o=-3$) and its shifted value for each
edge. In offline replay, the parity bit selects one half of a
$1024\times7$-bit ROM at address $512(C\bmod2)+S$, giving
\begin{equation}
 X=L_{C\bmod 2}(S),\qquad N_q=128C+X,\qquad
 N_{2q}=64C+\lfloor X/2\rfloor .
 \label{eq:parity}
\end{equation}
Only the current edge enters eq.~\eqref{eq:parity}. The supported raw
addresses were $5\le k_A\le220$ and $5\le k_B\le225$.

For both parities $p$, the non-increasing tables satisfy
$L_p(10)=127$, $L_p(445)=0$ and $L_p(S)-L_p(S+2)\le1$.
If each address decreases by zero or one, $S$ decreases by at most
two and $X$ increases by at most one. A complete sweep therefore
visits every fine and stored code. At the clock boundary the
transition from $128C+127$ to $128(C+1)$ is one count, as is the
transition from $64C+63$ to $64(C+1)$. A standalone RTL simulation
checked all 95\,472 valid combinations of addresses and parity,
both boundary transitions and counter rollover. This digital check
does not measure physical bin widths.

\subsection{Calibration and replay on separate runs}
Both runs had been examined for timing offsets. Only the first
entered LUT fitting and selection. The second provides a retrospective
test with the same clock-divider phase. For training we applied the validity,
latency and address cuts to the first candidate per launch. Linear fits to shifted timestamps in alternating
sets of pairs provided reference positions for 87\,360 pairs in
360 batches. For each parity, dynamic programming partitioned the
ordered sums into 128 groups to minimise squared position error.

We refined the thresholds on 4608 further batches, retaining two
or more adjacent sums and at least one calibration hit per code.
The quadratic loss combined edge and interval errors at $q$ and
$2q$. We varied the origin ($-1.5q$ to 0 in steps of $0.25q$),
the interval weight ($4^j$, $j=0,\ldots,4$) and the stored-time
weight (1, 4 or 16). To rank the 105 fits we added the mean edge RMS over both
steps to the stored interval SDs at 32, 64 and $128\ns$ weighted
4, 3 and 1. Each SD was the larger estimate with or without the
single-candidate cut. The best fit used an origin shift of $-0.75q$,
interval weights $(1,3,1)\times16$ relative to unit edge weight,
and a stored-time weight of 16.

\begin{table}[!htb]
\centering
\caption{Second FEE3 run with the revised configuration. Standard
deviations in ps for 989\,808 of 1\,175\,040 pairs with one candidate
per pulse. Edge residuals use the fits described in
section~\ref{sec:events}. Intervals are measured directly. $f_{\rm opp}$ is the percentage of pairs
with opposite coarse-count parities.}
\label{tab:parity}
\small
\setlength{\tabcolsep}{4pt}
\begin{tabular}{@{}lrrrrrrrr@{}}
\toprule
&&&\multicolumn{3}{c}{Fine time ($q$)}&\multicolumn{3}{c}{Stored time ($2q$)}\\
\cmidrule(lr){4-6}\cmidrule(l){7-9}
Spacing & Pairs & $f_{\rm opp}$ & Midpoint & Shift & LUTs & Midpoint & Shift & LUTs\\
\midrule
Edges & 989\,808 & --- & 21.681 & 17.572 & 16.858 & 24.983 & 21.503 & 21.010\\
\midrule
$32\ns$ & 117\,130 & 0.0 & 16.513 & 16.513 & 15.895 & 24.750 & 24.713 & 24.765\\
$40\ns$ & 106\,688 & 49.2 & 25.813 & 18.884 & 17.397 & 30.833 & 26.359 & 25.643\\
$64\ns$ & 116\,658 & 0.0 & 18.447 & 18.447 & 17.852 & 25.961 & 26.028 & 25.863\\
$128\ns$ & 115\,691 & 0.0 & 20.000 & 20.000 & 19.297 & 26.001 & 26.292 & 25.575\\
$392\ns$ & 106\,550 & 44.1 & 27.643 & 22.195 & 21.195 & 32.684 & 28.077 & 27.429\\
$792\ns$ & 106\,454 & 62.1 & 30.612 & 22.987 & 21.541 & 35.358 & 28.793 & 27.798\\
$1032\ns$ & 106\,388 & 34.3 & 27.186 & 22.997 & 22.128 & 32.386 & 28.960 & 28.113\\
$1592\ns$ & 107\,105 & 73.8 & 31.510 & 22.890 & 21.271 & 35.979 & 28.844 & 27.747\\
$1800\ns$ & 107\,144 & 23.1 & 23.970 & 21.133 & 20.543 & 29.762 & 27.572 & 27.297\\
\bottomrule
\end{tabular}
\end{table}

\begin{figure}[tb]
\centering
\includegraphics[width=\linewidth]{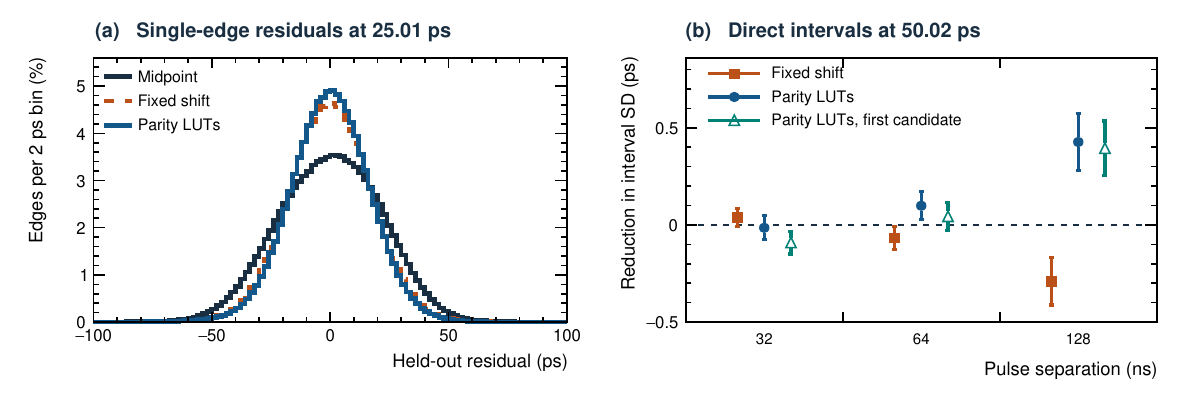}
\caption{Offline validation of the parity LUTs. (a) Fine-time residuals for the
1\,979\,616 edges in table~\ref{tab:parity}. (b) Reduction in
stored interval SD relative to the unshifted midpoint for the
same selection. Open triangles include pulses with later candidates.
Bars give pointwise 95\% percentile intervals from 8192 paired
resamples of the 512 complete rounds with the tables fixed.}
\label{fig:parity}
\end{figure}

The fixed shift accounted for most of the single-edge improvement
(table~\ref{tab:parity}). The raw-sum LUTs reduced the SD by a
further $0.714\ps$ at $q$ and $0.493\ps$ at $2q$ (paired 95\%
intervals 0.690--0.738 and 0.466--$0.521\ps$). Interchanging the
even and odd LUTs increased the fine-time SD to $32.565\ps$.

At $40\ns$, 49.2\% of pairs had opposite parities. We split the
stored intervals into the four ordered parity combinations and
applied the variance decomposition of section~\ref{sec:events}.
With the parity LUTs the between-group term fell from 354.81 to
$1.44\ps^2$, while the within-group term rose from 595.84 to
$656.14\ps^2$. The interval SD fell by $5.189\ps$ relative to the
midpoint (95\% interval 5.065--$5.315\ps$).

At 32, 64 and $128\ns$ both pulses shared parity. A fixed shift
cancelled at $q$, but truncation moved only positive even positions
on even counts. At $128\ns$, just one timestamp moved in 23.6\%
of pairs and the interval variance rose by $15.19\ps^2$. For the
LUT correction $\delta$ to interval $I$, the variance change was
$\operatorname{Var}(\delta)+2\operatorname{Cov}(I,\delta)
=(791.90-813.91)\ps^2$.

The stored SD fell by $0.427\ps$ at $128\ns$ (0.281--$0.575\ps$)
and $0.099\ps$ at $64\ns$ (0.026--$0.172\ps$) relative to the
midpoint. The $64\ns$ lower bound fell to $-0.005\ps$ after
Bonferroni adjustment for nine separations. At $32\ns$ the gain
was $-0.015\ps$ ($-0.076$ to $+0.046\ps$).

The single-candidate cut excluded edges near the clock boundary.
On even and odd counts, respectively, 121 and 119 fine codes and
61 and 60 stored codes were populated. Allowing later echoes
retained 1\,117\,244 pairs and populated all codes on both parities.
The gains at 128, 64 and $32\ns$ became $+0.395$, $+0.044$ and
$-0.091\ps$ (figure~\ref{fig:parity}).

The tables did not transfer directly to the earlier configuration
(section~\ref{sec:events}). The stored $128\ns$ interval SD rose
from 26.334 to $27.893\ps$. Refitting the tables and position
origin on its 360 calibration batches gave $26.059\ps$.

\section{Conclusions}
For two monotone lines with full coverage and fixed alignment,
the circular midpoint retains every code if both readings are
always eligible. Joint calibration reduced the reconstructed
zero-delay RMS from 8.304 to $8.114\ps$ and the stored RMS from
15.046 to $14.907\ps$. In the double-pulse test the two calibrations
differed on 1.7\% of fine timestamps. The corresponding residual
SD reductions were $0.026\ps$ at $q$ and $0.049\ps$ at $2q$.

Coarse-count parity accounted for a third of the residual variance.
Calibrating the raw address sum by parity reduced the stored
single-edge residual SD from 24.983 to $21.010\ps$ in offline replay.
The interval gain depended on the parity of both pulses. The
mapping preserves the full code range with a one-count step across
each clock boundary.

\acknowledgments

This work was supported by the Young Scientists Fund of the National
Natural Science Foundation of China under Grant No.~12505223.

During the preparation of this work, the author used OpenAI Codex~\cite{codex}
to draft and edit the English text, assist with the calibration
algorithm and data analysis, and prepare simulation tests and figures.
The author reviewed and edited the material and takes full
responsibility for the content of this article.

\section*{Data availability}
Data will be made available on request.

\bibliographystyle{JHEP}
\bibliography{references}
\end{document}